\documentclass[aps,prl,nobibnotes,reprint,raggedbottom,superscriptaddress,amsmath,amssymb]{revtex4-2}
\usepackage[T1]{fontenc}
\usepackage{amsmath,amssymb,graphicx,bm}
\usepackage[hidelinks]{hyperref}
\graphicspath{{figures/}}
\usepackage{color}
\begin{document}
\title{Continuously Tunable Spin Supercurrents through Magnetic Symmetry Breaking in Compensated Magnets}
\author{Tong Zou}
\affiliation{State Key Laboratory of Quantum Functional Materials, Department of Physics, Guangdong Provincial Key Laboratory of Topological Matter, and Guangdong Basic Research Center of Excellence for Quantum Science, Southern University of Science and Technology (SUSTech), Shenzhen 518055, China}
\author{Song-Bo Zhang}
\email{songbozhang@ustc.edu.cn}
\affiliation{International Center for Quantum Design of Functional Materials, Hefei National Research Center for Physical Sciences at the Microscale, and Department of Physics, University of Science and Technology of China, Hefei, Anhui 230026, China}
\affiliation{Hefei National Laboratory, University of Science and Technology of China, Hefei 230088, China}
\author{Qihang Liu}
\email{liuqh@sustech.edu.cn}
\affiliation{State Key Laboratory of Quantum Functional Materials, Department of Physics, Guangdong Provincial Key Laboratory of Topological Matter, and Guangdong Basic Research Center of Excellence for Quantum Science, Southern University of Science and Technology (SUSTech), Shenzhen 518055, China}
\affiliation{Quantum Science Center of Guangdong--Hong Kong--Macao Greater Bay Area (Guangdong), Shenzhen 518045, China}
\begin{abstract}
The interplay between superconductivity and spin-split bands in compensated magnets, including altermagnets, offers new opportunities for unconventional pairing and spin-polarized supercurrents. 
In altermagnetic superconductors, the symmetry connecting opposite-spin sublattices restricts pure transverse spin-current generation to specific crystallographic directions. 
Here, we show that breaking this symmetry unlocks continuous directional control of spin supercurrents in a compensated magnet evolving from an altermagnet to a compensated ferrimagnet.
Through spin-space-group analysis and self-consistent calculations, we classify the allowed odd-parity spin-triplet pairing channels and identify the leading instabilities, revealing a competition between equal-spin and opposite-spin pairing.
Remarkably, in the equal-spin triplet state, magnetic symmetry breaking continuously rotates the directions of spin-current compensation from the crystal diagonals, while the loss in transverse conversion efficiency is only quadratic in the symmetry-breaking strength. Purely transverse spin supercurrents persist over a broad parameter range, beyond which longitudinal compensation is no longer possible. 
Our results establish magnetic symmetry breaking as a route to continuous directional control of spin supercurrents, with broad implications for superconducting spintronics.

\end{abstract}
\maketitle

\textit{Introduction.}\textemdash
Unconventional compensated magnets, including altermagnets (AMs) and compensated ferrimagnets (cFiMs), have emerged as a versatile platform for exotic spin-dependent phenomena, combining vanishing net magnetization with distinctive spin-resolved electronic structures~\cite{chen2026}. Unlike conventional antiferromagnets, the opposite-spin sublattices in AMs are mapped onto each other by a real-space crystal symmetry other than pure spatial inversion ($\mathcal{P}$) or translation (\ensuremath{\tau})~\cite{smejkal2022,smejkal2022b,mazin2022,jungwirth2024,jungwirth2025}. This symmetry constraint guarantees equal and opposite magnetic moments---ensuring a zero net magnetization---while simultaneously enforcing a momentum-dependent, non-relativistic spin splitting. Such characteristic band structures of AMs bring rich opportunities into the realm of superconductivity~\cite{zhu2023,zhang2024,alam2025}. In centrosymmetric AMs, inversion symmetry connects states with identical spins at opposite momenta, while opposite-spin states are energy-displaced. This can favor equal-spin triplet pairing over conventional spin-singlet pairing~\cite{zhu2023,chakraborty2024,decarvalho2024,leraand2025}, offering opportunities for topological superconductivity and Majorana modes~\cite{ghorashi2024,chatterjee2025,fu2026,liudeng2026}. Such pairing also enables unconventional superconducting transport phenomena, including superconducting diode effects~\cite{banerjee2024,chakraborty2025,sim2025,sahoo2026} and triplet-mediated Josephson supercurrents~\cite{li2026}. More recently, the spin-current dynamo effect in AMs has been proposed~\cite{monkman2026}, whereby a driven charge supercurrent generates a pure transverse spin supercurrent. However, the symmetry connecting opposite-spin sublattices in AMs also imposes constraints on their spin-resolved superfluid responses, restricting the generation of pure transverse spin supercurrents to specific crystallographic directions.

On the other hand, compensated ferrimagnets (cFiMs) offer a possible route to overcome this symmetry-imposed restriction~\cite{yuan2024,liu2025}. Their opposite-spin sublattices are no longer related by the altermagnetic sublattice-exchange symmetry, although magnetic compensation can still occur without symmetry protection~\cite{guo2026}. Therefore, cFiMs remove the constraints relating the spin-resolved superfluid stiffnesses along different crystal axes, allowing the spin-current compensation direction to deviate from the symmetry-selected directions of AMs. Meanwhile, inversion symmetry can remain intact, supporting zero-momentum equal-spin pairing. This raises a central question: can the spin-current dynamo effect be continuously tuned while maintaining a sizable pure transverse spin supercurrent? More broadly, how does magnetic symmetry breaking affect superconducting pairing instabilities and topological properties?

\begin{figure}[t]
\centering
\includegraphics[width=0.8\linewidth]{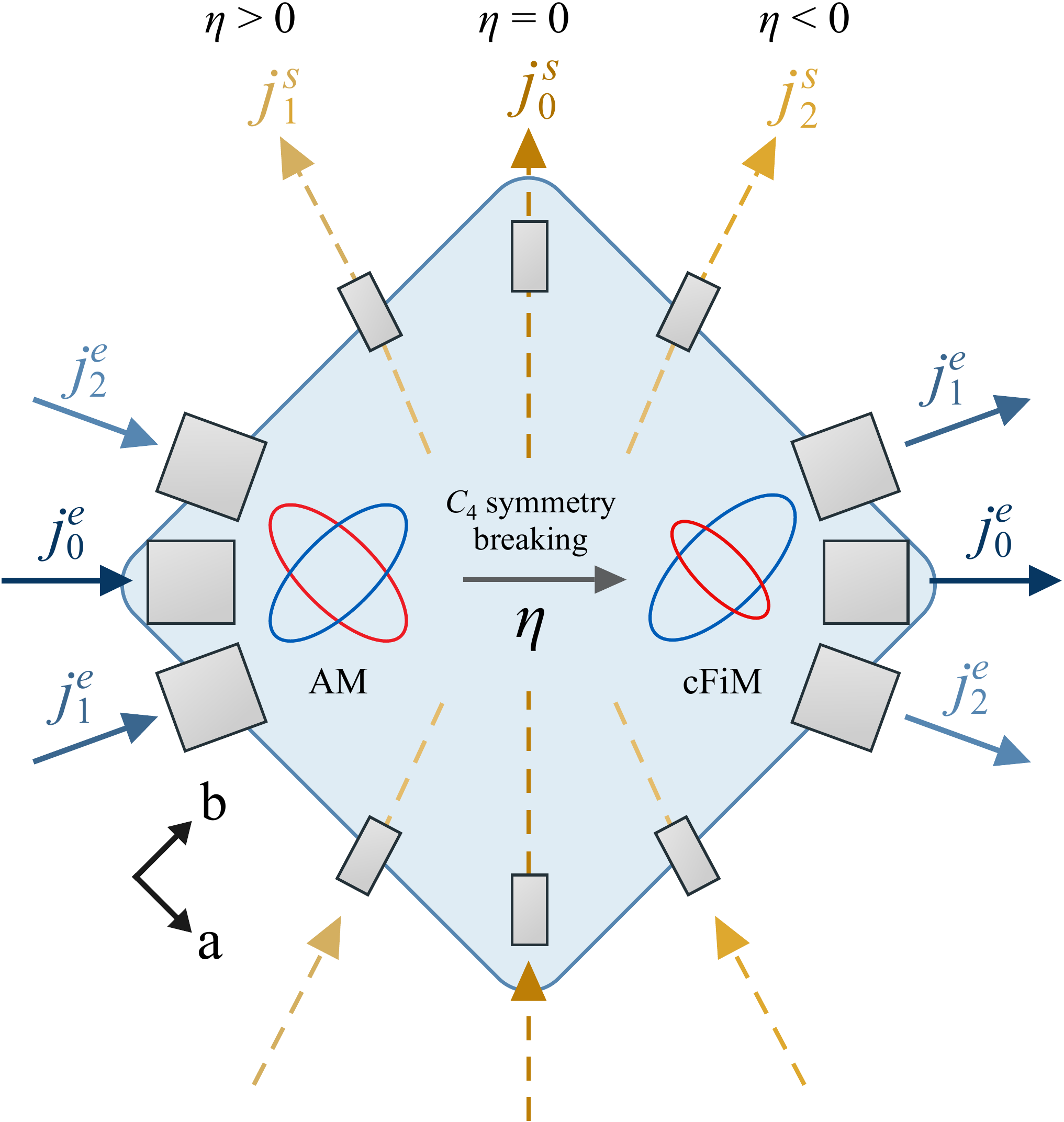}
\caption{Tunable spin-current dynamo effect in a superconducting compensated magnet. An applied charge current $\mathbf{j}^{e}_{i}$ (solid blue arrow) generates a pure spin-polarized supercurrent $\mathbf{j}^{s}_{i}$ (dashed gold arrow) transverse to $\mathbf{j}^{e}_{i}$, where $i = 0, 1, 2$ labels the cases for $\eta = 0$, $\eta > 0$, and $\eta < 0$, respectively. In the parent altermagnet (AM, $\eta = 0$), the $\{C_2||C_4\}$ symmetry restricts pure transverse spin-current generation to charge flow along the crystal diagonal ($\mathbf{j}_0^e$, with crystal axes $\mathbf{a}, \mathbf{b}$ oriented at $45^\circ$). Breaking the combined spin-flip and rotation symmetry ($\eta\neq0$) allows the required charge-current direction to move across the diagonal as $\eta$ changes sign. The cFiM label denotes a magnetically compensated realization of the broken symmetry (Supplemental Sec.~S1). Red and blue ellipses represent the Fermi contours of the two spin sectors.}\label{fig:0}
\end{figure}

Here we address these questions using a two-dimensional (2D) effective model in which the altermagnetic symmetry is explicitly broken by a momentum-independent parameter \ensuremath{\eta}. 
We first classify the allowed triplet pairing channels under the residual symmetry and determine self-consistently their leading instabilities through the linearized gap equation. The resulting phase diagrams reveal the competition between equal-spin and opposite-spin pairing as functions of interaction strengths and band parameters. Focusing on the equal-spin superconducting state, we demonstrate that \ensuremath{\eta} continuously shifts the spin-current compensation directions away from the crystallographic directions [Fig.~\ref{fig:0}]. Near the altermagnetic limit, the angular shift is linear in $\eta$, whereas the fractional loss of the peak transverse polarization is quadratic in $\eta$. This allows the direction of pure transverse spin supercurrents to be tuned with only a small initial loss in conversion efficiency. Moreover, the same symmetry-breaking parameter can drive topological phase transitions through spin-selective gap closings, accompanied by the corresponding changes in the edge spectrum. Our results establish symmetry reduction as a means of controlling the direction of pure transverse spin supercurrents and reveal its broader consequences for superconducting pairing and topology.

\textit{Model and pairing state.}\textemdash
We consider a 2D square lattice with opposite spin polarizations on its two sublattices $A$ and $B$. In the absence of spin-orbit coupling, we describe its low-energy electronic structure by an effective two-band model,
\begin{equation}
h_{0}\left( \mathbf{k} \right) = \xi_{\mathbf{k}}\sigma_{0} + h_{\mathbf{k}}\sigma_{z},
\label{eq:1}
\end{equation}
where ${\bf k}=(k_x,k_y)$ is the in-plane crystal momentum, $\sigma_0$ and $\sigma_{z}$ are the identity and third Pauli matrices, respectively. The spin-independent dispersion is $\xi_{\mathbf{k}} = -2t(\cos k_x+\cos k_y)-\mu$, with $t$ the nearest-neighbor hopping amplitude and $\mu$ the chemical potential. The effective spin-dependent field $h_{\mathbf{k}} = t_{\rm am}(\cos k_x-\cos k_y)+\eta$ has a $d$-wave exchange component of amplitude $t_{\rm am}$ and a momentum-independent component $\eta$ that parametrizes the breaking of the symmetry relating the magnetic sublattices. This symmetry can be broken, for example, by uniaxial strain~\cite{ma2021,guo2026}, ordered cation substitution~\cite{yuan2024}, or an out-of-plane electric field in a layer with vertically separated magnetic sublattices~\cite{guo2026}.

\begin{figure}[t]
\centering
\includegraphics[width=0.96\linewidth]{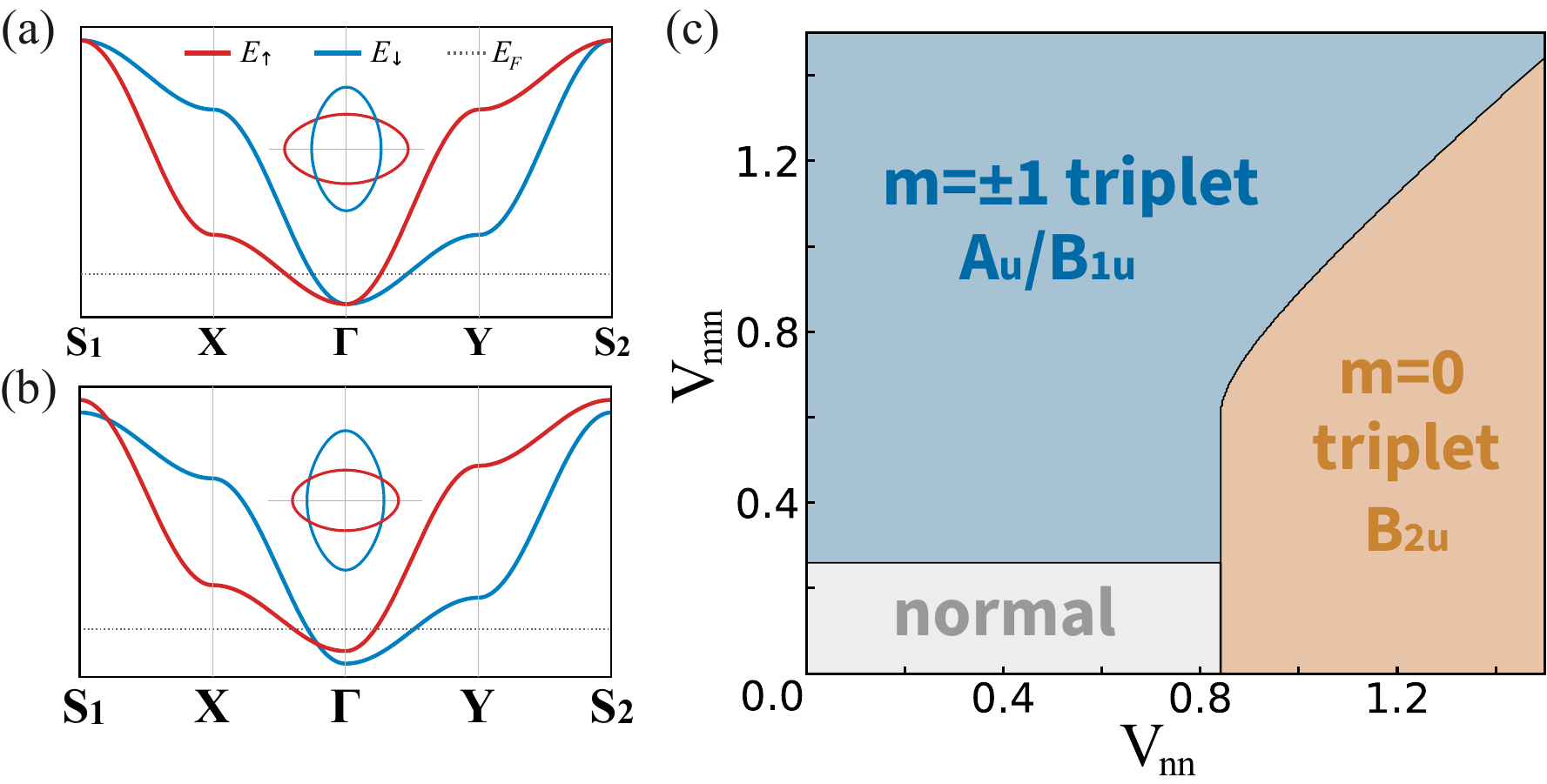}
\caption{Spin-resolved bands and leading pairing instabilities. (a,b) Schematic bands and Fermi contours (insets) illustrating the parent altermagnet in (a) and the splitting at $\Gamma$ when the sublattice-exchange symmetry is broken in (b). Red and blue denote spin up and spin down, respectively. The dotted line marks the Fermi level. (c) Calculated interaction phase diagram at $\mu=-0.58$, $\eta=0.05$, $t=0.15$, $t_{\rm am}=0.05$, and zero pair momentum. Blue marks the leading equal-spin instability ($m=\pm1$), orange the leading opposite-spin instability ($B_{2u}$, $m=0$), and gray the region with no detected onset under the criterion in Supplemental Sec.~S2.}\label{fig:1}
\end{figure}

When $\eta=0$, Eq.~\eqref{eq:1} reduces to the minimal two-band model for a $d$-wave AM with the spin group symmetry $\{C_{2}||C_{4}\}$, consisting of a twofold
spin rotation that reverses the collinear spin and a fourfold real-space rotation. In the effective model, this symmetry exchanges the two spin sublattices and the spin-resolved Fermi contours to guarantee a zero net magnetization, while simultaneously protecting the degeneracy at the $\Gamma$ point [Fig.~\ref{fig:1}(a)]. A finite $\eta$ breaks the $C_{4}$ rotation and splits the bands at $\Gamma$ by $2|\eta|$ [Fig.~\ref{fig:1}(b)]. In the resulting cFiM model, magnetic compensation depends on the sublattice moments~\cite{liu2025}. Inversion persists for all $\eta$, so states at $k$ and $-k$ on the same spin band remain degenerate and can form an equal-spin pairing.

To determine when magnetic compensation survives this splitting, we consider localized orbitals that carry the magnetic order and distinct itinerant orbitals that form the paired bands. The ordered local spins on the two sublattices are parametrized as $\langle S_A^z\rangle=S+\ell$ and $\langle S_B^z\rangle=-S+\ell$, where $S$ and $\ell$ denote the staggered and uniform components of the local spins, respectively. 
While the parent AM symmetry enforces $\ell=0$, breaking the sublattice-exchange symmetry allows the two local spins to acquire unequal magnitudes.
In the strong-exchange limit, the low-energy states are $\vert A\uparrow\rangle$ and $\vert B\downarrow\rangle$. Opposite on-site energy shifts $+\delta$ and $-\delta$ on sublattices $A$ and $B$ capture the inequivalent crystal environments of the itinerant orbitals. Projecting onto the two low-energy states then yields $\eta = \delta - J\ell$ (Supplemental Sec.~S1~\cite{SM}). The total spin moment per magnetic cell is
\begin{equation}
 M_{\rm tot}^z=-\mu_B\left[2g_{\rm loc}\ell
                  +\tfrac{g_e}{2}(n_\uparrow-n_\downarrow)\right],
 \label{eq:cell-moment}
\end{equation}
where $n_s=N^{-1}\sum_{\mathbf k}\langle c_{\mathbf{k},s}^{\dagger}c_{\mathbf{k},s}\rangle$ is the number of itinerant electrons with spin $s=\uparrow,\downarrow$ per magnetic unit cell in the superconducting state, $N$ is the number of magnetic unit cells, and $g_{\rm loc}$ and $g_e$ are the spin $g$ factors of the localized and itinerant electrons, respectively.
Within the spin-only approximation, we adopt the free-electron spin $g$ factor, $g_{\mathrm{loc}}=g_e\simeq2$. Then the magnetic compensation condition $M_{\mathrm{tot}}^z=0$ reduces to
\begin{equation}
  \ell=\frac{n_\downarrow-n_\uparrow}{4}.
\end{equation}
Thus, an imbalance in the itinerant spin populations can be compensated by unequal magnitudes of the antiparallel local spins.
For the transport parameters used below at $\eta=0.01$, the self-consistent superconducting state gives $n_\uparrow\approx0.042$ and $n_\downarrow\approx0.062$, corresponding to an itinerant magnetic moment of $+0.019\,\mu_B$ per magnetic unit cell. Magnetic compensation therefore requires $\ell\approx0.005$. In Supplemental Sec.~S1~\cite{SM}, we construct a locally stable solution satisfying this condition while retaining $\eta=0.01$. Maintaining magnetic compensation as $\eta$ varies depends on the response of the localized moments.

Superconducting pairing in the model is driven by density-density interactions on nearest-neighbor and next-nearest-neighbor bonds. With the spin-sublattice correspondence assumed in the effective description, we treat $V_{nn}$ and $V_{nnn}$ as phenomenological parameters. The nearest-neighbor attraction $V_{nn}$ couples opposite sublattices and favors opposite-spin pairs. The next-nearest-neighbor attraction $V_{nnn}$ acts within each sublattice and favors equal-spin pairs. Unless otherwise specified, we set $t = 0.15$, $t_{\rm am} = 0.05$, $\mu = -0.58$, $V_{nn} = 0.77$, and $V_{nnn} = 0.94$ throughout this work. All energies are expressed in a common unit, with $k_{\mathrm{B}} = 1$.

Breaking the spin-group operation $\{ C_{2} || C_{4}|\tau\}$ from the parent AM phase with the oriented spin-space group (OSSG) $P_{}^{\overline{1}}4_{2}/_{}^{1}m_{}^{\overline{1}}n{_{}^{1}m}^{\infty_{001}m}1$ leaves the OSSG $C{}^{1}m{}^{1}m{}^{1}m^{\infty m}1$ in the Chen--Liu symbol~\cite{yu2026,liu2026}. In the absence of spin-orbit coupling, the triplet $\mathbf{d}\left( \mathbf{k} \right)$ vector is classified by the irreducible representations of the spatial point group $mmm$, which remains after factoring out the spin-only subgroup of the residual spin-point group ${_{}^{1}m}^{1}m^{1}m^{\infty m}1$. Restricting to $p$-wave order yields four symmetry-adapted triplet pairing channels with different $\mathbf{d}\left( \mathbf{k} \right)$ basis functions shown in Table~\ref{tab:channels} corresponding to the odd-parity irreducible representations of $mmm$: the equal-spin channels $A_{u}$ and $B_{1u}$, and the opposite-spin channels $B_{2u}$ and $B_{3u}$ (End Matter A).

\begin{table}[t]
\caption{Odd-parity triplet channels in the symmetry-reduced model. The irreducible representations label the finite $mmm$ subgroup. Here $f_{x} = \sin k_{x}$, $f_{y} = \sin k_{y}$, $u$, $v$, and $w$ are independent amplitudes, and $m$ denotes the pair-spin projection along $z$.}\label{tab:channels}
\begin{ruledtabular}
\begin{tabular}{ccccc}
\begin{tabular}{@{}c@{}}Pairing\\[-2pt] potential\end{tabular} & Irrep & $\mathbf{d}$-vector & Explicit form & Pair spin \\
\hline
$\Delta_{1}$ & $A_{u}$ & $\mathbf{d} = (uf_{x},\ vf_{y},\ 0)$ & $\uparrow \uparrow + \downarrow \downarrow$ & $m = \pm 1$ \\
$\Delta_{2}$ & $B_{1u}$ & $\mathbf{d} = (vf_{y},\ uf_{x},\ 0)$ & $\uparrow \uparrow + \downarrow \downarrow$ & $m = \pm 1$ \\
$\Delta_{3}$ & $B_{2u}$ & $\mathbf{d} = (0,\ 0,\ wf_{x})$ & $\uparrow \downarrow + \downarrow \uparrow$ & $m = 0$ \\
$\Delta_{4}$ & $B_{3u}$ & $\mathbf{d} = (0,\ 0,\ wf_{y})$ & $\uparrow \downarrow + \downarrow \uparrow$ & $m = 0$ \\
\end{tabular}
\end{ruledtabular}
\end{table}

Figure~\ref{fig:1}(c) illustrates the competition between equal-spin and opposite-spin pairing as a function of the interaction strengths $V_{nn}$ and $V_{nnn}$. Even at fixed interaction strengths, the leading pairing instability can be tuned by the chemical potential $\mu$ and the symmetry-breaking parameter $\eta$, as shown in Fig.~\ref{fig:3} of End Matter A. We focus hereafter on the equal-spin sector, where the two equal-spin channels in Table~\ref{tab:channels} together span independent $p_x$ and $p_y$ amplitudes on each spin band. For the branch with opposite orbital chiralities, we write
\begin{equation}
\begin{aligned}
 \Delta_{\uparrow\uparrow}(\mathbf k)&=-u_\uparrow f_x+i v_\uparrow f_y,\\
 \Delta_{\downarrow\downarrow}(\mathbf k)&=\phantom{-}u_\downarrow f_x+i v_\downarrow f_y .
\end{aligned}
\label{eq:3}
\end{equation}
For both transport and topology we minimize the grand potential over all four nonnegative amplitudes (Supplemental Sec.~S3~\cite{SM}). The two spin condensates are decoupled, so reversing the chirality of either one leaves its energy and stiffness unchanged. 
By varying $\eta$ at a fixed temperature $T = 0.001$, we investigate how breaking the sublattice-exchange symmetry redistributes the imposed charge current between the two spin condensates.

\begin{figure*}[!t]
\centering
\includegraphics[width=\linewidth]{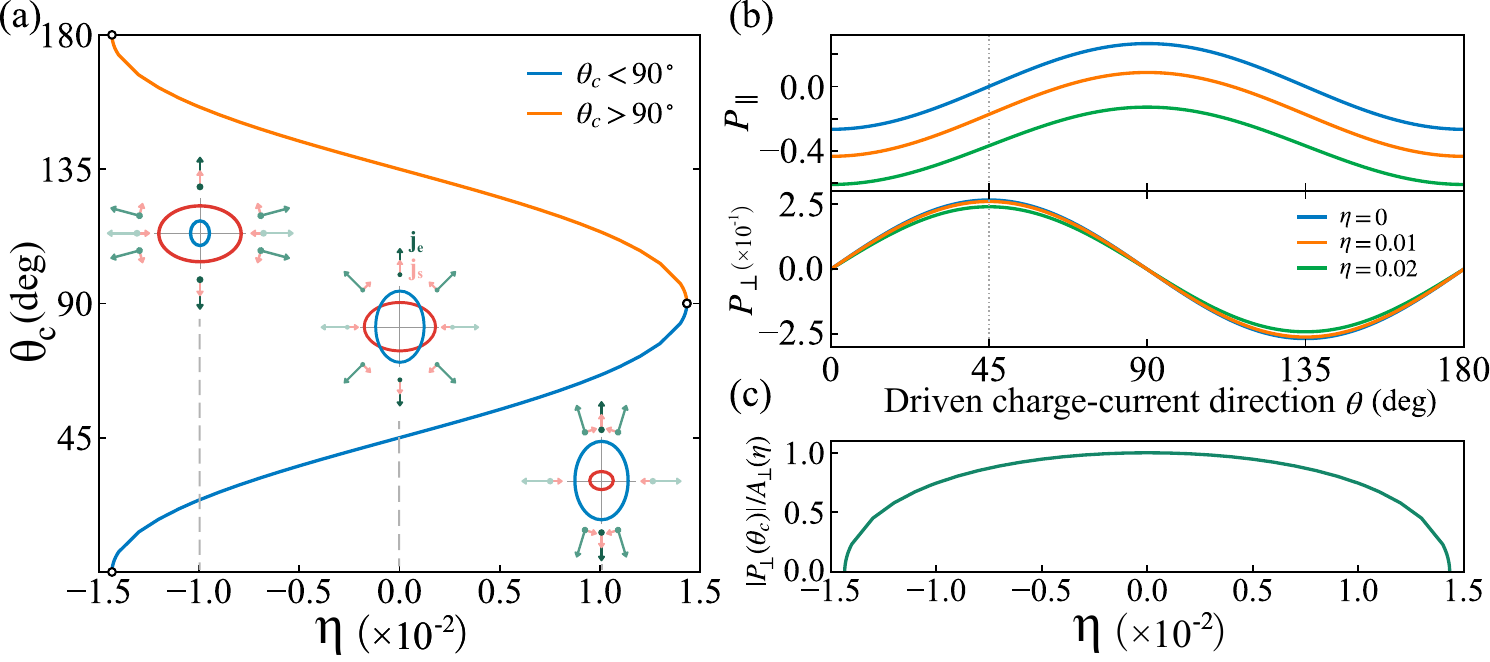}
\caption{Tunable spin dynamo response. (a) Evolution of the compensation angles $\theta_{c}$, defined by the vanishing longitudinal spin-current polarization $P_{\parallel} = 0$, as a function of the symmetry-breaking parameter $\eta$. The blue and orange curves correspond to $\theta_{c} < 90^{\circ}$ and $\theta_{c} > 90^{\circ}$, respectively. Insets schematically illustrate the current configurations at representative values of $\eta$. (b) Angular dependence of the longitudinal ($P_{\parallel}$) and transverse ($P_{\perp}$) spin-current polarizations for different values of $\eta$. (c) Fraction of the peak transverse polarization retained at compensation, $|P_{\perp}(\theta_c,\eta)|/A_{\perp}(\eta)$, where $A_{\perp}(\eta)=\max_{\theta}|P_{\perp}(\theta,\eta)|$ is the peak for diagonal charge flow at the same $\eta$.}\label{fig:2}
\end{figure*}

\textit{Tunable spin-current dynamo.}\textemdash
In the parent AM ($\eta=0$), a charge supercurrent along a crystal diagonal gives the two equal-spin condensates opposite transverse current components. Their transverse charge currents cancel and their spin currents add, producing the spin-current dynamo described by Monkman et al.~\cite{monkman2026}. However, breaking the sublattice-exchange symmetry can rotate the charge-current direction for which the spin current is purely transverse [Fig.~\ref{fig:2}(a)]. The insets schematically illustrate the spin-resolved Fermi surfaces and the charge- and spin-current configurations for representative values of $\eta$. On the first-quadrant branch, positive $\eta$ rotates the charge drive toward the $y$ axis and negative $\eta$ toward the $x$ axis. The pure spin supercurrent rotates with the drive and remains perpendicular to it.

Conservation of $S_z$ leaves the uniform relative phase of the two
equal-spin condensates free. We impose identical phase twists on both
condensates along each crystal axis [Eq.~\eqref{eq:common-twist}], fixing
the net relative twist to zero. In the uniform state, both condensates
then share the same gauge-invariant pair momentum
$\mathbf p=\hbar\nabla\varphi_\sigma-2e\mathbf A/c$.
With the stiffnesses from Eqs.~\eqref{eq:A5} and~\eqref{eq:A6}, the sum
and difference of the currents $\mathbf j_\sigma=\widehat\rho_\sigma\mathbf p$
give the charge and spin currents in charge-current units, $\mathbf{j}^{e} = \left( {\widehat{\rho}}_{\uparrow} + {\widehat{\rho}}_{\downarrow} \right)\mathbf{p}$ and $\mathbf{j}^{s} = \left( {\widehat{\rho}}_{\uparrow} - {\widehat{\rho}}_{\downarrow} \right)\mathbf{p}$. 
Unequal stiffnesses couple the common and relative phase gradients in the
free energy [Eq.~\eqref{eq:phase-energy}]. The mixed term is linear in
the relative gradient, so its derivative can yield a finite spin current
even at zero relative twist [Eq.~\eqref{eq:common-spin-current}].
If the uniform relative twist could relax freely at fixed common momentum,
energy minimization would give $\mathbf j^s=0$.

The stiffness tensors are diagonal in the crystal axes $x$ and $y$. The spin current along each axis is thus proportional to the corresponding charge-current component, $j_{i}^{s} = P_{i}j_{i}^{e}$, with polarization
\begin{equation}
P_{i} = \frac{\rho_{\uparrow ,ii} - \rho_{\downarrow ,ii}}{\rho_{\uparrow ,ii} + \rho_{\downarrow ,ii}},\quad i = x,y
\label{eq:5}
\end{equation}
characterizing the relative contributions of the two spin sectors to the supercurrent along a principal axis. 

To examine the directional spin-current response, we consider a charge current flowing along the in-plane direction $\mathbf{n} = \left( \cos\theta,\sin\theta \right)$. The longitudinal and transverse spin-current polarizations are given by
\begin{subequations}
\begin{align}
P_{\parallel}(\theta) & 
  = \frac{P_{x} + P_{y}}{2} + \frac{P_{x} - P_{y}}{2}\cos{2\theta},\label{eq:6} \\
P_{\perp}(\theta) & 
   = \frac{P_{y} - P_{x}}{2}\sin{2\theta}.\label{eq:7}
\end{align}
\end{subequations}
When present, the two compensation directions in $0<\theta<\pi$ are $\theta_c$ and $\pi-\theta_c$. The parent spin-group operation $\{C_{2}||C_{4}\}$ exchanges the spin sectors and interchanges $x$ and $y$. It imposes $P_{x} = - P_{y}$, so the longitudinal polarization vanishes at $45^{\circ}$ and $135^{\circ}$ (modulo $180^{\circ}$), where the transverse response is largest. This reduces to the spin-current dynamo effect of superconducting AMs~\cite{monkman2026}.

A finite $\eta$ releases this constraint, allowing the compensation directions to deviate continuously from the crystal diagonals. A purely transverse spin-current response occurs when $P_{\parallel}\left( \theta_{c} \right) = 0$, giving
\begin{equation}
{\tan^{2}\theta}_{c} = - {P_{x}}/{P_{y}},\quad\quad P_{x}P_{y} < 0.
\label{eq:8}
\end{equation}
As shown in Fig.~\ref{fig:2}(a), increasing $\eta > 0$ continuously shifts both compensation angles $\theta_{c}$ toward the $y$ axis, whereas $\eta < 0$ shifts them toward the $x$ axis.
On the first-quadrant branch, the angular shift $\delta\theta_c=\theta_c-\pi/4$ is linear in $\eta$ near the AM limit. At each $\eta$, diagonal charge flow maximizes the transverse polarization, with amplitude $A_{\perp}(\eta)\equiv\max_{\theta}|P_{\perp}(\theta,\eta)|=|P_x-P_y|/2$ [Fig.~\ref{fig:2}(b)]. The fraction retained at compensation is
\begin{equation}
 \frac{|P_{\perp}(\theta_c,\eta)|}{A_{\perp}(\eta)}
 =\cos(2\delta\theta_c)
 =1-2(\delta\theta_c)^2+O(\delta\theta_c^4).
 \label{eq:comp-efficiency}
\end{equation}
The efficiency loss is therefore quadratic in $\eta$ near the AM limit. At the magnetically compensated point ($\eta=0.01$), $P_x\approx-0.434$ and $P_y\approx0.087$. Their opposite signs ensure a purely transverse direction, while their unequal magnitudes place it at $65.9^\circ$, where the response retains $74.5\%$ of its peak [Fig.~\ref{fig:2}(c)].

When one principal polarization crosses zero (around $|\eta|\approx 0.014$), the two compensation directions merge onto a crystal axis where the spin current vanishes. Beyond this threshold (e.g., at $\eta=0.02$), $P_x$ and $P_y$ share the same sign, so longitudinal compensation is no longer possible and any oblique charge drive generates a transverse spin current accompanied by a finite longitudinal component. 
Overall, breaking the altermagnetic $\{C_2|| C_4\}$ symmetry enables continuous tuning of the pure transverse spin-current conversion direction without physically rotating the crystal.

\textit{Discussion.}\textemdash
We demonstrate that breaking the characteristic spin-exchange symmetry of an AM provides a versatile route to controlling superconducting pairing and spin-current conversion in a magnet with inequivalent spin sublattices. The same symmetry breaking can also drive a topological transition. For the superconducting state with opposite chiralities in the two spin sectors [cf. Eq.~\eqref{eq:3}], the spin-up gap at $\Gamma$ closes when $\eta=0.02$ for $\mu=-0.58$. Once the gap reopens, only the spin-down sector supports chiral Majorana edge modes (End Matter B). Notably, this transition occurs beyond the loss of spin-current compensation at $|\eta|\simeq0.014$, which is set by the relative signs of $P_x$ and $P_y$. The direction of pure spin supercurrents can thus be continuously tuned within the same topological phase.

We note that longitudinal spin-current compensation and magnetic compensation reflect different properties of the same state. The former depends on the directional stiffnesses, whereas the latter requires cancellation of the equilibrium spin moments [Eq.~\eqref{eq:cell-moment}]. Whether an applied strain preserves zero total spin moment over a finite range depends on how it modifies the itinerant bands and local ordered moments. Local magnetic order can coexist with superconductivity even if it carries a net moment, as observed in $\mathrm{EuFe_2(As_{0.85}P_{0.15})_2}$~\cite{nandi2014}.

Recently, signatures of $d$-wave altermagnetic spin splitting have been observed in the $A$V$_2X_2$O family of vanadium-based compounds, including KV$_2$Se$_2$O~\cite{jiang2025,wang2026,yang2026}, Rb$_{1-\delta}$V$_2$Te$_2$O~\cite{zhang2025}, and RbV$_2$Se$_2$O~\cite{mu2026}.
Intriguingly, experimental evidence for possible intrinsic superconductivity has also emerged in Na$_{2-x}$V$_2$Se$_2$O~\cite{sun2026na} and pressurized CsV$_2$Se$_2$O~\cite{li2026cs}.
Theoretical work has further identified equal-spin triplet pairing as the leading superconducting instability in this family~\cite{franz2026}.
These findings point to vanadium oxychalcogenides as a promising platform for testing our prediction.

\begin{acknowledgments}

We thank Zegang Liu and Tianyu Liu for valuable discussions and constructive comments that helped improve this work. This work was supported by the National Key R\&D Program of China (2025YFA1411300), National Natural Science Foundation of China (12525410), Guangdong Provincial Quantum Science Strategic Initiative (GDZX2601003 and GDZX2401002), Guangdong Provincial Key Laboratory of Topological Matter (Grant No.
2026B1212010004), Shenzhen Science and Technology Program (RCJC20221008092722009), the Innovative Team of General Higher Educational Institutes in Guangdong Province (2020KCXTD001) and Center for Computational Science and Engineering of Southern University of Science and Technology.

\end{acknowledgments}

\bibliography{references}
\clearpage

\setcounter{equation}{0}
\renewcommand{\theHequation}{\theequation}
\renewcommand{\theequation}{A\arabic{equation}}
\section{End Matter A. Pairing instabilities and phase stiffness}\label{end-matter-a.-pairing-classification}

For the triplet gap $\Delta=(\mathbf d\cdot\bm\sigma)i\sigma_y$, we obtain the bases in Table~\ref{tab:channels} by projecting the six functions $k_j\sigma_i$ ($j=x,y$ and $i=x,y,z$) onto the representations of the residual finite subgroup. In the parent spin-point group $^{\overline{1}}4/^{1}m^{1}m^{\overline{1}}m$ (No.~27), the corepresentations $B_\mu^{3\mu}B_{-\mu}^{1\mu}$ and $B_0^{3\mu}B_0^{1\mu}$ reduce to $A_u\oplus B_{1u}$ and $B_{2u}\oplus B_{3u}$, respectively~\cite{parshukov2025,feng2025,maeda2025,parshukov2025b}. For $d_z=0$, the pair-spin polarization obeys
\begin{equation}
  2[i\mathbf d(\mathbf k)\times\mathbf d^*(\mathbf k)]_z
  = |\Delta_{\uparrow\uparrow}(\mathbf k)|^2-|\Delta_{\downarrow\downarrow}(\mathbf k)|^2 .
  \label{eq:A1}
\end{equation}
Unequal gap magnitudes at the same momentum thus give nonunitary pairing. At $\eta=0$ the parent symmetry relates the two magnitudes at momenta separated by a fourfold rotation. Finite $\eta$ removes that constraint. A related mechanism allows piezomagnetically active strain to favor one equal-spin component~\cite{khodas2026}.

We take the short-range attraction to be

\begin{equation}
H_{\rm int} = - V_{nn}\sum_{\left\langle i,j \right\rangle}^{}n_{i}n_{j} - V_{nnn}\sum_{\left\langle \left\langle i,j \right\rangle \right\rangle}^{}n_{i}n_{j}.
\label{eq:A2}
\end{equation}

Here $n_i$ is the density at site $i$. Each bond is counted once and positive $V$ denotes attraction. In the equal-spin sector we take the same $V_{nnn}$ on both spin bands and allow no pair transfer between them. With vertices $\sqrt{2}f_i$ $(i=x,y)$, reflection symmetry makes the uniform kernel diagonal (Supplemental Sec.~S2). Its eigenvalues are
\begin{equation}
 \lambda_{s,i}(T)=\frac{V_{nnn}}{N}
 \sum_{\mathbf k}f_i^2(\mathbf k)
 \frac{\tanh[\xi_{\mathbf{k},s}/(2T)]}{\xi_{\mathbf{k},s}}.
 \label{eq:A3}
\end{equation}
The first equal-spin instability occurs when $\max_{s,i}\lbrack\lambda_{s,i}(T_c)\rbrack=1$.
When one spin band reaches this criterion first, the incipient condensate occupies that band and is nonunitary. The parent symmetry enforces $\lambda_{\uparrow x}=\lambda_{\downarrow y}$ and $\lambda_{\uparrow y}=\lambda_{\downarrow x}$ at $\eta=0$, so both spins have the same onset temperature there.

\begin{figure}[tbp]
\centering
\includegraphics[width=0.7\linewidth,clip]{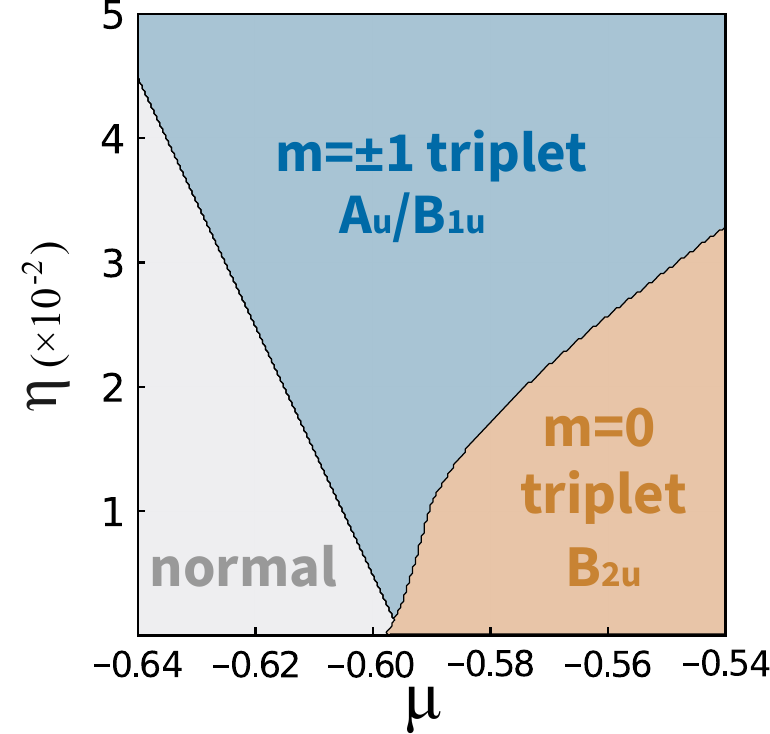}
\caption{Leading uniform pairing instability in the $(\mu,\eta)$ plane at $V_{nnn}=0.70$, $V_{nn}=0.80$, $t=0.15$, and $t_{\rm am}=0.05$. Blue marks the equal-spin region and orange the opposite-spin region. The $B_{2u}$ and $B_{3u}$ onsets are degenerate at $\eta = 0$. For positive $\eta$, $B_{2u}$ leads in the orange region. Gray denotes the normal region where no pairing instability is detected within the investigated temperature range ($T_{\min}=10^{-5}$).}\label{fig:3}
\end{figure}

Figure~\ref{fig:3} compares the equal-spin onset with those of the $B_{2u}$ and $B_{3u}$ channels, calculated with the opposite-spin attraction $V_{nn}$. The phase boundary marks a crossing of the leading onset temperatures. At $\mu=-0.58$ and $\eta=0$, the degenerate $B_{2u}$ and $B_{3u}$ modes lead. At $\eta=0.01$, $B_{2u}$ leads with $T_c=0.0212$, compared with $0.0142$ for equal-spin pairing. At $\eta=0.02$, equal-spin pairing leads with $T_c=0.0218$, compared with $0.0188$ for $B_{2u}$.

For an equal-spin gap $\Delta_\sigma(\mathbf k)$, the quasiparticle energy entering the stiffness is

\begin{equation}
E_{\mathbf{k},\sigma} = \sqrt{\xi_{\mathbf{k},\sigma}^{2} + |\Delta_\sigma(\mathbf{k})|^2}.
\label{eq:A5}
\end{equation}

We use the gaps in Eq.~\eqref{eq:3}. We define the per-spin stiffness by the current response to the full pair momentum, with electron and hole momenta shifted by $\pm\mathbf p_\sigma/(2\hbar)$ at zero vector potential. The integral $\int_k$ averages over the full Brillouin zone once per spin. With $\beta = 1/T$ and momentum derivatives taken along axes $i$ and $j$, it reads

\begin{equation}
\begin{aligned}
\rho_{\sigma,ij}
 &= \frac{e}{4\hbar^2}\int_k \biggl[
 \partial_i\partial_j\xi_{\mathbf{k},\sigma}
 \left(1-\frac{\xi_{\mathbf{k},\sigma}}{E_{\mathbf{k},\sigma}}
 \tanh\frac{\beta E_{\mathbf{k},\sigma}}{2}\right)\\
 &\quad{}-\frac{\beta}{2}\partial_i\xi_{\mathbf{k},\sigma}\,
 \partial_j\xi_{\mathbf{k},\sigma}
 \operatorname{sech}^2\frac{\beta E_{\mathbf{k},\sigma}}{2}\biggr].
\end{aligned}
\label{eq:A6}
\end{equation}

\textit{Phase gradients and the common phase twist.}---At fixed
amplitudes, write each equal-spin gap as
\(\Delta_\sigma(\mathbf k,\mathbf r)
=\Delta_\sigma^{(0)}(\mathbf k)e^{i\varphi_\sigma(\mathbf r)}\).
Since the model conserves \(S_z\), the bulk energy is independent of a
uniform relative phase. Defining
\(\varphi_c=(\varphi_\uparrow+\varphi_\downarrow)/2\) and
\(\varphi_s=(\varphi_\uparrow-\varphi_\downarrow)/2\), we write the two
pair momenta as \(\mathbf p_{\uparrow,\downarrow}=\mathbf p_c\pm\mathbf p_s\),
where
\begin{equation}
  \mathbf p_c=\hbar\nabla\varphi_c-2e\mathbf A/c,\qquad
  \mathbf p_s=\hbar\nabla\varphi_s .
\label{eq:phase-momenta}
\end{equation}
For the two decoupled spin sectors, the gradient energy density is
\begin{equation}
\begin{aligned}
  f_{\rm grad}
  &=\frac{1}{4e}\sum_\sigma
    \mathbf p_\sigma^{T}\widehat{\rho}_\sigma\mathbf p_\sigma \\
  &=\frac{1}{4e}\bigl(
    \mathbf p_c^{T}\widehat{\rho}_+\mathbf p_c
    +\mathbf p_s^{T}\widehat{\rho}_+\mathbf p_s
    +2\mathbf p_s^{T}\widehat{\rho}_-\mathbf p_c\bigr),
\end{aligned}
\label{eq:phase-energy}
\end{equation}
with \(\widehat{\rho}_\pm=\widehat{\rho}_\uparrow\pm\widehat{\rho}_\downarrow\).
The mixed term gives a spin current even at zero relative twist:
\begin{equation}
  \left.\mathbf j^s\right|_{\mathbf p_s=0}
  =\left.2e\,\frac{\partial f_{\rm grad}}{\partial\mathbf p_s}
    \right|_{\mathbf p_s=0}
  =\widehat{\rho}_-\mathbf p_c .
\label{eq:common-spin-current}
\end{equation}
If the uniform relative twist is free to relax at fixed \(\mathbf p_c\),
minimization gives $\partial f_{\rm grad}/\partial\mathbf p_s=0$ and hence $\mathbf j^s=0$.

To realize the common twist considered in the main text, consider a uniform
two-dimensional sample with twisted periodic boundary conditions along
both crystal axes. In the gauge \(\mathbf A=0\), impose
\begin{equation}
  \varphi_\sigma(\mathbf r+L_i\hat{\mathbf e}_i)
  -\varphi_\sigma(\mathbf r)=q_iL_i,\qquad i=x,y ,
\label{eq:common-twist}
\end{equation}
where $\mathbf r$ denotes position, $\hat{\mathbf e}_i$ is the unit
vector along crystal axis $i$, and $L_i$ is the sample length along
that axis. Both spins acquire the same phase increment $q_iL_i$, with
$q_i=\mathbf q\cdot\hat{\mathbf e}_i$ the imposed phase twist per unit
length. The uniform solution then has
$\mathbf p_s=0$ and $\mathbf p_c=\hbar\mathbf q$.
To direct the charge current along a compensation direction
$\hat{\mathbf n}_c$, one chooses
$\mathbf q\parallel\widehat{\rho}_+^{-1}\hat{\mathbf n}_c$.
At compensation the bulk spin current is perpendicular to the resulting
charge current. Spin transfer into a side contact would also depend on
the spin transmission at that interface.

\setcounter{equation}{0}
\renewcommand{\theHequation}{\theequation}
\renewcommand{\theequation}{B\arabic{equation}}
\section{End Matter B. Topological transition and edge states}\label{end-matter-b.-topological-transition-and-edge-states}

For the equal-spin solution of Eq.~\eqref{eq:3}, the Bogoliubov--de Gennes (BdG) Hamiltonian separates into two blocks. In the Nambu basis $(c_{\mathbf{k},s},c^\dagger_{-\mathbf{k},s})$ they read
\begin{equation}
\mathcal{H}_{s}\left( \mathbf{k} \right) = \xi_{\mathbf{k},s}\tau_{z} - s u_s\sin k_{x}\tau_{x} - v_s\sin k_{y}\tau_{y},
\label{eq:B1}
\end{equation}
where $s = \pm 1$ denotes spin up and down, respectively, and $\tau_{i}$ are Pauli matrices in Nambu space. The Chern number $C_{s}$ of the occupied band in each block is evaluated using the gauge-invariant discretized method of Fukui, Hatsugai, and Suzuki~\cite{fukui2005}. On the chosen branch, for a gapped block with $u_s,v_s>0$, it can also be expressed analytically as
\begin{equation}
 C_s=-\frac{s}{2}
 \left(m_{\Gamma s}+m_{Ms}-m_{Xs}-m_{Ys}\right),
 \label{eq:B2}
\end{equation}
where $m_{Ps}={\operatorname{sgn}\xi}_{Ps}$, $\Gamma=(0,0)$, $X=(\pi,0)$, $Y=(0,\pi)$, and $M=(\pi,\pi)$. The total Chern number is $C=C_{\uparrow}+C_{\downarrow}$.

\begin{figure}[b]
\centering
\includegraphics[width=\linewidth]{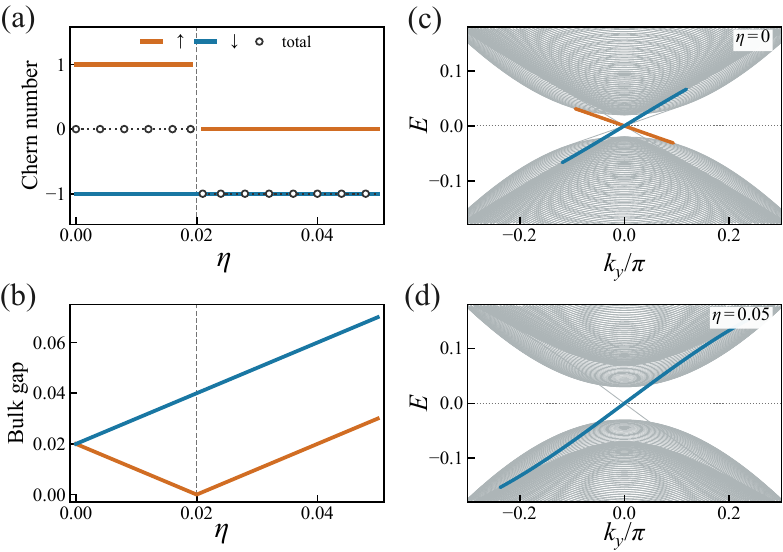}
\caption{Spin-selective topological transition on the opposite-chirality branch of Eq.~\eqref{eq:3}. (a) Spin-resolved and total Chern numbers. At $\eta_c=0.02$, $C_\uparrow$ and $C$ are undefined. (b) Minimum bulk quasiparticle energy in each spin sector. (c,d) Strip spectra at $\eta=0$ and $0.05$. Color highlights modes localized at the left edge, with orange for spin up and blue for spin down. Gray includes the opposite edge and bulk-like states. Parameters are $t=0.15$, $t_{\rm am}=0.05$, $\mu=-0.58$, $V_{nnn}=0.94$, and $T=0.001$. The strip uses the uniform self-consistent bulk amplitudes on $N_x=160$ sites, with periodic boundary conditions along $y$.}\label{fig:4}
\end{figure}

At $\eta = 0$ the spin Chern numbers are $(C_{\uparrow}, C_{\downarrow}) = (1, -1)$ [Fig.~\ref{fig:4}(a)]. Increasing $\eta$ raises the spin-up band minimum at $\Gamma$. Both $p$-wave form factors vanish there, so the spin-up quasiparticle gap closes [Fig.~\ref{fig:4}(b)] when

\begin{equation}
\xi_{\Gamma \uparrow} = - 4t - \mu + \eta_{c} = 0,\quad\quad\eta_{c} = 4t + \mu = 0.02.
\label{eq:B3}
\end{equation}

Above $\eta_c$ the spin-up band lies entirely above the chemical potential and can be deformed to zero pairing without closing its gap. It remains trivial even when $v_\uparrow$ vanishes. The spin-down sector retains $C_{\downarrow} = -1$. The strip spectra in Fig.~\ref{fig:4}(c,d) resolve this change at an edge. At $\eta = 0$ the two sectors supply counterpropagating Majorana branches protected by spin conservation. At $\eta = 0.05$ a single spin-down chiral branch remains, as required by the total Chern number $C = -1$.

Each decoupled spin sector can also choose the complex-conjugate gap. This reverses its Chern number while preserving the bulk energy and common-drive stiffness. At $\eta=0$ the same-chirality choices therefore give $C=\pm2$, with two copropagating branches per edge. The counterpropagating pair in Fig.~\ref{fig:4}(c) describes the opposite-chirality choice. For the opposite-spin candidates in Supplemental Fig.~S3, both bulk spectra are gapless. The $x$ boundary supports localized branches for $B_{2u}$ and no corresponding isolated branch for $B_{3u}$.

\end{document}